\documentclass[12pt,titlepage]{article} 

\usepackage[utf8]{inputenc}
\usepackage{graphicx}
\usepackage{amsthm}
\usepackage{setspace}
\usepackage[a4paper]{geometry}

\usepackage{amsmath}

\usepackage[T1]{fontenc}
\usepackage[utopia]{mathdesign}

\newtheorem{theorem}{Theorem}

\newtheorem{assumption}{Assumption}
\newtheorem{remark}{Remark}

\newcommand{\tr}{\text{tr }}       
\newcommand{\vectorization}{\text{vec}}

\title{{\large FEDERAL UNIVERSITY OF MINAS GERAIS \\
Department of Electronic Engineering}
\\[2.5cm]
\Large Technical Report
\\[0.5cm]
\large A Study of the Nonlinear Dynamics of Alternating Least Squares as Applied to Bayesian Subspace Identification
}

\author{\\[3cm] Alexandre Rodrigues Mesquita}

\begin{document}
\maketitle

\abstract{This report characterizes the nonlinear dynamics associated with the Alternating Least squares approach to Bayesian subspace identification. The fixed points of this dynamics are characterized. The linearized dynamics is then employed to compute the steady state variance and other quantities that may help in the design of improved estimators. One possible application case is in fixing the state space realization obtained by the estimator.}

\maketitle

\section{Introduction}
\label{sec:introduction}

Subspace system identification methods rely on the estimation of subspaces encoded by a large number of parameters and may greatly benefit from variance reduction techniques such as regularization, shrinkage and Bayesian inference.  In the context of subspace identification, Bayesian methods have been introduced in \cite{mesquita2024robust} and have shown a great potential to reduce the estimation error, especially in the worst case scenarios, which may encompass a combination of low signal-to-noise ratio and predominant process noise.

Two questions that remain open regarding this method are: 1) how to best select the hyperparameters of the Bayesian prior in order to reduce the estimation risk? 2) how to best extract the system matrices from the posterior distribution? To advance these questions, this report aims for a deeper understanding of the nonlinear dynamics associated to the Gibbs sampler that generates the posterior distribution. In particular, we characterize the fixed points of this dynamics and employ the the linearized dynamics to compute its steady state variance and related quantities that may help in the design of improved estimators. Some possible application cases discussed here are: a) fixing the state space realization obtained by the estimator; b) selecting the prior hyperparameter optimally; c) selecting the simulation horizon of the Gibbs sampler.

\section{Subspace identification framework and the alternating least squares approach}
\label{sec:problem}

Following Qin \cite{qin2006overview}, We make use of the extended state space model
\begin{equation}
Y_f = \Gamma_f X_k + H_f U_f + G_f E_f
\label{eq:mod0}
\end{equation}
and its predictor form
\begin{equation}
Y_f = H_{fp} Z_p + H_f U_f + G_f E_f
\enspace,
\label{eq:main}
\end{equation}
where the available data is arranged in block Hankel matrices. Here $Y_f$ is the Hankel matrix of future outputs, $U_f$ is the Hankel matrix of future inputs, $E_f$ is the Hankel matrix of future noise inputs. The past information is collected in $Z_p = [U_p^T ~ Y_p^T]^T$ up to the horizon $p>n_x$ and also arranged in Hankel matrices. $X_k$ is the matrix of hidden state vectors and it is related to $Z_p$ by $X_k=L_pZ_p$. The matrices $\Gamma_f$, $H_f$, $H_{fp}$, $L_p$ and $G_f$ are parameters that are functions fo the discrete-time system matrices $(A,[B K],C,[D I])$. We denote by $n_o$ the number of outputs, by $n_i$ the number os inputs and by $n_x$ the dimension of the state space.

As a consequence, $\Gamma_f$ is the extended observability matrix as defined by $\Gamma_f = [C~ CA~ \cdots ~CA^{f-1}]^T$ and it plays an important role in obtaining the system matrices from the column space of $H_{fp}Z_p$.

The Alternating Least Squares Bayesian Approach  assumes a prior distribution as below.

\begin{assumption}
Suppose the Hankel matrix $Y_f$ is of size $fn_o\times N$. Let $\mathcal{G}\subset \mathbb{R}^{fn_o\times fn_o}$ be the set of non-singular block lower triangular Toeplitz matrices with blocks of size $n_o\times n_o$. The following set of conditionally independent priors is assumed:

\begin{align}
\Gamma_f &= \bar{G}_f \Xi_\Gamma \Lambda_\Gamma^{-1/2} \label{eq:gammaprior}\\
H_f &= \bar{G}_f \Xi_H \Lambda_H^{-1/2} \\
L_p &= \Lambda_L^{-1/2} \Xi_L Z_p^\dagger \label{eq:lpprior}\\
G_f &\in \mathcal{G}, ~ p(G_f) \propto \frac{1}{|\mathsf{G}_{11}|^{fn_o}} 
\enspace,
\label{eq:Gprior}
\end{align}
where the $\Xi_{(\cdot)}$ matrices are random matrices with the appropriate dimensions and whose elements are independent, normally distributed random variables with unit variance and zero mean, the $\Lambda_{(\cdot)}$ matrices are fixed hyperparameters, $\mathsf{G}_{11}$ is the first $n_o\times n_o$ block in the diagonal of $G_f$ and $\bar{G}_f:=G_f/|\mathsf{G}_{11}|^f$.
\label{ass:ass1}
\end{assumption}

This prior, which reflects the desired SVD decomposition of $H_{fp} = \Gamma_fL_p$, allows for a computational procedure that decomposes as a Gibbs sampler with simple steps, namely, it alternates between regularized least squares steps in the row space and the column space of $H_{fp}$.

Applying our given priors to (\ref{eq:mod0}) with $X_p$ and $G_f$ known, we have a Gaussian linear model whose posterior can be easily computed. On the other hand, if we regard $\Gamma_f, H_f$ and $G_f$ as known, we have a second Gaussian linear model whose posterior is well-known. The more intricate posterior for $G_f$ was derived in \cite{mesquita2024robust}. The Markov chain whose stationary distribution is the desired posterior is then given by the equations:

\begin{align}
&H_f^{(n)}
 = \mathbb{T}_{f,n_i} \left(\left(
 Y_f
 \left[
 \begin{array}{c}
 X_p^{(n-1)} \\
 U_f
\end{array}  
\right]^T
\left(
\Sigma_1^{(n)}
\right)^{-1}
\gamma^{(n)}
+
\bar{G}_f^{(n-1)}\Xi_{\Gamma,H}^{(n)}\left(
\Sigma_1^{(n)}\right)^{-1/2}
\right)_{1:fn_o,r+1:r+fn_i}
\right)
\label{eq:regressionGammaH}
\\
&\Gamma_f^{(n)} 
 = (Y_f-H_f^{(n)}U_f)
( X_p^{(n-1)})^T
\left(
\Sigma_\Gamma^{(n)}
\right)^{-1}
\gamma^{(n)}
+
\bar{G}_f^{(n-1)}\Xi_{\Gamma}^{(n)}\left(
\Sigma_\Gamma^{(n)}\right)^{-1/2}
\label{eq:reg1}
\\
&L_p^{(n)}
 = 
\left(\Sigma_2^{(n)}\right)^{-1}
\Gamma_f^{(n)T}\Psi_e^{(n)}
(Y_f-H_f^{(n)}U_f)Z_p^\dagger 
+
\left(\Sigma_2^{(n)}\right)^{-1/2}\Xi_L^{(n)}Z_p^\dagger
\label{eq:reg2}
\\
&(G_f^{(n)})^{-1}_{[(f-1)n_o+1:fn_o,:]} = [\mathsf{N}_1 ~ \mathsf{N}_2 \cdots \mathsf{N}_{f-1} ~ \Theta^{(n)}_L] (\Omega_L^{(n)})^{-1}   \label{eq:posti22}
\end{align}
where
\begin{align}
\label{eq:Sigma1}
&\Sigma_1^{(n)} = 
 \left[
 \begin{array}{c c}
 \Lambda_\Gamma & 0\\
 0 & \Lambda_H \\
\end{array}  
\right]+
 \left[
 \begin{array}{c}
 X_p^{(n-1)} \\
 U_f
\end{array}  
\right]
 \left[
 \begin{array}{c}
 X_p^{(n-1)} \\
 U_f
\end{array}  
\right]^T
\gamma^{(n)}
\\
\label{eq:sigma2}
&\Sigma_2^{(n)}
 = 
\Gamma_f^{(n)T}\Psi_e^{(n)}\Gamma_f^{(n)}
+\Lambda_L
\\
\label{eq:sigmagamma}
&\Sigma_\Gamma^{(n)} = 
 \Lambda_\Gamma 
+
 X_p^{(n-1)} 
(X_p^{(n-1)})^T
\gamma^{(n)}
\enspace. 
\\
&\Omega^{(n)} = (\mathcal{T}_{f\times f}^T\otimes I_{n_o})(I_f\otimes\mathcal{E}^{(n)}(\mathcal{E}^{(n)})^T )(\mathcal{T}_{f\times f}\otimes I_{n_o}) \\
&\mathcal{E}^{(n)} = Y_f - \Gamma_f^{(n)}L_p^{(n)}Z_p -H_f^{(n)}U_f \label{eq:posti2}\\
&\Theta^{(n)} \sim \mathcal{W}_{n_o}(I_{n_o},fN-fn_o+1) \\
\enspace.
\end{align}
and $\gamma^{(n)}=1/|\mathsf{G}_{11}^{(n-1)}|^{2f}$, $\Psi_e^{(n)} = \left(G_f^{(n-1)}(G_f^{(n-1)})^T\right)^{-1}$, $r=\text{rank}(\Lambda_\Gamma)$, $\Xi_{\Gamma,H}^{(n)}$ and $\Xi_{L}^{(n)}$ are random matrices whose components are independently drawn from a unit normal distribution; $\mathbb{T}_
{f,n_i}$ denotes the operation of creating a block lower triangular Toeplitz matrix from the last block row of the input matrix; $\mathcal{T}_{f\times f}$ is the matrix that maps the last column of an upper triangular Toeplitz matrix of dimension $f\times f$ to its vectorization, i.e., $\vectorization(\mathcal{G}) = \mathcal{T}_{f\times f} (\mathcal{G}_{[:,f]})$ for $\mathcal{G}$ a lower triangular Toeplitz matrix of row-length $f$. $\mathcal{W}_{d}(\mathsf{V},\mathsf{n})$ denotes the $d$-dimensional Wishart distribution of $\mathsf{n}$ degrees of freedom and scale matrix $\mathsf{V}$. $\Omega_L^{(n)}$ and $\Theta_L^{(n)}$ denote the lower triangular part of the Cholesky decomposition of $\Omega^{(n)}$ and $\Theta^{(n)}$, $\mathsf{N}_\ell$ are random $n_o\times n_o$ matrices whose components are iid with zero mean and unit variance.

\section{Fixed points of the Gibbs Sampler}

The following theorem gives the stationary points of the Gibbs sampler assuming that $H_f$ and $G_f$ are at equilibrium and in the low noise limit.

\begin{theorem}
Consider the deterministic recursion given by
\begin{equation}
X_p^{(n)}
 = 
\left(\Sigma_2^{(n)}\right)^{-1}
\Gamma_f^{(n)T}\bar{\Psi}_e
(Y_f-\bar{H}_fU_f)\Pi_{Z_p}
\label{eq:regg2}
\end{equation}
\begin{equation}
\Gamma_f^{(n)} 
 = (Y_f-\bar{H}_fU_f)
( X_p^{(n-1)})^T
\left(
\Sigma_\Gamma^{(n)}
\right)^{-1}
\bar{\gamma}
\label{eq:regg1}
\end{equation}
where  
$\Sigma_\Gamma^{(n)} = 
 \Lambda_\Gamma 
+
 X_p^{(n-1)} 
(X_p^{(n-1)})^T
\bar{\gamma}
$
, $
\Sigma_2^{(n)}
 = 
\Gamma_f^{(n)T}\bar{\Psi}_e\Gamma_f^{(n)}
+\Lambda_L
$
and $\bar{\Psi}_e =\bar{\gamma} \left(\bar{G}_f\bar{G}_f^T\right)^{-1}$, where $\bar{G}_f$, $\bar{\gamma}$ and $\bar{H}_f$ are the stationary values of $\bar{G}_f^{(n)}$, $\gamma^{(n)}$ and $H_f^{(n)}$. Assume that $\Lambda_\Gamma$ and $\Lambda_L$ are positive definite diagonal matrices. Given the singular value decomposition
\begin{equation}
\bar{G}_f^{-1}(Y_f-\bar{H}_fU_f)\Pi_{Z_p} = USV^T
\enspace,
\end{equation}
the fixed points $\bar{X}_p$ and $\bar{\Gamma}_f$ of this recursion satisfy
\begin{align}
\bar{X}_p &= \bar{S}^{1/2} (\Lambda_\Gamma/\Lambda_L)^{1/4} P V^T\\  
\bar{\Gamma}_f &= \bar{G}_fUP^T\bar{S}^{1/2} (\Lambda_L/\Lambda_\Gamma)^{1/4} \\  
\bar{G}_f^{-1}\bar{\Gamma}_f \bar{X}_p &= UP^T\bar{S} P V^T \\
\bar{S} &= [PSP^T - (\Lambda_\Gamma\Lambda_L)^{1/2}/\bar{\gamma}]_+
\enspace,
\end{align}
where $P$ is any signed permutation matrix.

\end{theorem}
\begin{proof}
Replacing (\ref{eq:regg1}) and (\ref{eq:mod0}) into (\ref{eq:regg2}) we find the following equation satisfied by the stationary state matrix $\bar{X}_p$:

\begin{equation}
\begin{split}
\bar{X}_p = (\Lambda_L+\bar{\gamma}^2(\Lambda_\Gamma+\bar{\gamma}\bar{X}_p\bar{X}_p^T)^{-1}\bar{X}_p X_p^T\Gamma_f^T\bar{\Psi}_e\Gamma_fX_p \bar{X}_p^T(\Lambda_\Gamma+\bar{\gamma}\bar{X}_p\bar{X}_p^T)^{-1})^{-1}
\cdot
\\
\cdot
\bar{\gamma}(\Lambda_\Gamma+\bar{\gamma}\bar{X}_p\bar{X}_p^T)^{-1}\bar{X}_pX_p^T\Gamma_f^T\bar{\Psi}_e\Gamma_fX_p
\end{split}
\label{eq:equi1}
\end{equation}

Moving the inverses to the left-hand side, we arrive at the condition:

\begin{equation}
\begin{split}
(\Lambda_\Gamma+\bar{\gamma}\bar{X}_p\bar{X}_p^T) \Lambda_L \bar{X}_p +\bar{\gamma}^2\bar{X}_p X_p^T\Gamma_f^T\bar{\Psi}_e\Gamma_fX_p \bar{X}_p^T(\Lambda_\Gamma+\bar{\gamma}\bar{X}_p\bar{X}_p^T)^{-1}\bar{X}_p
 = 
\\
\bar{\gamma}\bar{X}_pX_p^T\Gamma_f^T\bar{\Psi}_e\Gamma_fX_p
\label{eq:step1}
\end{split}
\end{equation}

Suppose for the moment that $\bar{X}_p$ is full row-rank and right multiply the equation by $\bar{X}_p^\dagger(\Lambda_\Gamma+\bar{\gamma}\bar{X}_p\bar{X}_p^T)$. Rearranging the terms, we obtain
\begin{equation}
\begin{split}
(\Lambda_\Gamma+\bar{\gamma}\bar{X}_p\bar{X}_p^T) \Lambda_L (\Lambda_\Gamma+\bar{\gamma}\bar{X}_p\bar{X}_p^T) 
 = 
\bar{\gamma}^2\bar{X}_p VS^2V^T\bar{X}_p^\dagger \Lambda_\Gamma
\end{split}
\enspace.
\end{equation}
Define $Y:=\bar{X}_pV$, whose inverse is $V^T\bar{X}_p^\dagger$ given that $\bar{X}_p$ is full row-rank. Since the left-hand side is symmetric, the right-hand side must satisfy \begin{equation}
YS^2Y^{-1}\Lambda_\Gamma = \Lambda_\Gamma Y^{-T}S^2Y^T
\iff
S^2Y^{-1}\Lambda_\Gamma Y^{-T} = Y^{-1}\Lambda_\Gamma Y^{-T}S^2
\enspace.
\end{equation}
This commutation relation is equivalent to $Y^{-1}\Lambda_\Gamma Y^{-T}$ being diagonal, which establishes that $ Y = {S_X}P$ for some signed permutation $P$ and some diagonal matrix ${S_X}$. Taking the matrix square root and solving for ${S_X}$, we conclude that
\begin{equation}
{S_X}^2 = PSP^T\Lambda_{\Gamma}^{1/2}\Lambda_L^{-1/2}-\Lambda_\Gamma /\bar{\gamma}
\enspace.
\end{equation}
By symmetry, following the same argument for the fixed point of $\Gamma_f$, we conclude that $U^T\bar{G}_f^{-1}\bar{\Gamma}_f = {P_\Gamma}S_\Gamma$, for a diagonal matrix ${S_\Gamma}$ and a signed permutation ${P_\Gamma}$ such that
\begin{equation}
{S_\Gamma}^2 = P_\Gamma^TS P\Lambda_{L}^{1/2}\Lambda_\Gamma^{-1/2}-\Lambda_L/\bar{\gamma}
\enspace.
\end{equation}
Further, by replacing $\bar{X}_p$ in the fixed point equation for $\Gamma_f$ in (\ref{eq:regg1}), and using the fact that $\Sigma_\Gamma$ must be diagonal, we conclude that $P_\Gamma=P^T.$ With this, we have the following singular value decomposition
\begin{equation}
\bar{G}_f^{-1}\bar{\Gamma}_f \bar{X}_p= UP^T{S_X}S_\Gamma P V^T
\enspace.
\end{equation}
From here we conclude that
\begin{equation}
\bar{S} = S_XS_\Gamma = PSP^T-(\Lambda_\Gamma\Lambda_L)^{1/2}/\bar{\gamma}
\enspace.
\label{eq:finalSbar}
\end{equation}
We further have that $S_X^2 = \bar{S} (\Lambda_\Gamma/\Lambda_L)^{1/2}$ and $S_\Gamma^2 = \bar{S} (\Lambda_L/\Lambda_\Gamma)^{1/2}$.

In the case $\bar{X}_p$ is not full rank, the same steps as above work by restricting (\ref{eq:step1}) to the row space of $\bar{X}_p$ and the resulting $\bar{S}$ would be restricted to the positive part of (\ref{eq:finalSbar}).
\end{proof}

\begin{remark}
Note that, since $U_f\Pi_{Z_p}\approx 0$ and $E_f\Pi_{Z_p}\approx 0$, then
\begin{equation}
USV^T\approx \bar{G}_f^{-1}\Gamma_fX_p
\enspace.
\end{equation} 
To assess the noise covariance, we have that
\begin{equation}
\bar{\mathcal{E}} = Y_f-\bar{\Gamma}_f\bar{X}_p -\bar{H}_fU_f= \bar{G}_fU(S-\bar{S})V^T + G_fE_f+H_f(I-U_fU_f^T(U_fU_f^T+\Lambda_H)^{-1})U_f
\enspace,
\end{equation}
which, given the approximations $\bar{G}_f\bar{G}_f^T/\bar{\gamma} = \bar{\mathcal{E}}\bar{\mathcal{E}^T}/N$, $U_f\Pi_{Z_p}\approx 0$,  $E_f\Pi_{Z_p}\approx 0$, $E_fU_f^T\approx 0$ and $\Lambda_H\approx 0$, allows us to conclude that
\begin{equation}
\frac{1}{\bar{\gamma}}\bar{G}_f\left(I-\frac{\bar{\gamma}}{N} U(S-\bar{S})^2U^T\right)\bar{G}_f^T \approx G_fG_f^T
\enspace,
\end{equation}
or, equivalently,
\begin{equation}
\frac{1}{\sqrt{\bar{\gamma}}}\bar{G}_f \approx G_f\left(I-\frac{\bar{\gamma}}{N} U(S-\bar{S})^2U^T\right)^{-1/2}
\enspace.
\end{equation}
\end{remark}

\begin{remark}
The above results show that the Gibbs sampler may follow a fixed realization for $\Gamma_f$ and $X_p$, being this realization controlled by the hyperparameters $\Lambda_\Gamma$ and $\Lambda_L$. In addition, at least in the limit of high signal-to-noise ratio, the subspace defined by $UU^T$ is preserved by the sampler, with most of the bias affecting the singular values.
\end{remark}

\section{The linearized Gibbs Sampler}

Suppose that $\Lambda=\Lambda_\Gamma=\Lambda_L$ and that $U_f\Pi_{Z_p}=0$. Then, the linearized model is given by the equations
\begin{equation}
\small
\begin{split}
\Delta X_p^{(n+1)} = \bar{\Sigma}_2^{-1}(\Delta\Gamma_f^{(n)})^T(\Psi_e-\Psi_e\bar{\Gamma}_f\bar{\Sigma}_2^{-1}\bar{\Gamma}_f^T\Psi_e)\Gamma_fX_p
-\bar{\Sigma}_2^{-1}\bar{\Gamma}_f^T\Psi_e\Delta{\Gamma}_f^{(n)}\bar{\Sigma}_2^{-1}\bar{\Gamma}_f^T\Psi_e\Gamma_fX_p
+\bar{\Sigma}_2^{-1/2}\Xi_L\Pi_{Z_p}
\end{split}
\end{equation}
and
\begin{equation}
\begin{split}
\Delta\Gamma_f^{(n)} = \Gamma_fX_p(I-\bar{\gamma}\bar{X}_p^T\bar{\Sigma}_\Gamma^{-1}\bar{X}_p)
\Delta (X_p^{(n)})^T\bar{\Sigma}_\Gamma^{-1}\bar{\gamma}
-\bar{\gamma}^2\Gamma_fX_p\bar{X}_p^T\bar{\Sigma}_\Gamma^{-1}
\Delta X_p^{(n)}\bar{X}_p^T
\bar{\Sigma}_\Gamma^{-1}
+\bar{G}_f\Xi_\Gamma\Sigma_\Gamma^{-1/2}
\end{split}
\end{equation}
Defining the change of variables $\tilde{\Gamma}^{(n)}=U^T\bar{G}_f^{-1}\Delta \Gamma^{(n)}$ and $\tilde{X}^{(n)}=\Delta X_p^{(n)}V$, assuming $P=I$ and defining $\bar{\Sigma}=\Lambda+\bar{\gamma}\bar{S}$, we have a simplified dynamics with left and right multiplications by diagonal matrices:
\begin{align}
\tilde{\Gamma}^{(n)} &= \bar{\gamma}S(I-\bar{\gamma}\bar{S}\bar{\Sigma}^{-1})(\tilde{X}^{(n)})^T\bar{\Sigma}^{-1}-\bar{\gamma}^2S\bar{S}^{1/2}\bar{\Sigma}^{-1}\tilde{X}^{(n)}\bar{\Sigma}^{-1}\bar{S}^{1/2}
+\Xi_{\tilde{\Gamma}}\bar{\Sigma}^{-1/2}
\\
\tilde{X}^{(n+1)} &=\bar{\gamma}\bar{\Sigma}^{-1}(\tilde{\Gamma}^{(n)})^T(I-\bar{\gamma}\bar{S}\bar{\Sigma}^{-1})S-\bar{\gamma}^2\bar{S}^{1/2}\bar{\Sigma}^{-1}\tilde{\Gamma}^{(n)}\bar{\Sigma}^{-1}\bar{S}^{1/2}S+\bar{\Sigma}^{-1/2}\Xi_{\tilde{X}}
\end{align}

Substituting the second equation in the first, se get
\begin{equation}
\begin{split}
\tilde{\Gamma}^{(n+1)} = \bar{\gamma}^2S^2(I-\bar{\gamma}\bar{S}\bar{\Sigma}^{-1})^2\tilde{\Gamma}^{(n)}\bar{\Sigma}^{-2}+\bar{\gamma}^4S\bar{S}\bar{\Sigma}^{-2}\tilde{\Gamma}^{(n)}\bar{\Sigma}^{-2}\bar{S}S
\\
-\bar{\gamma}^3S^2\bar{S}^{1/2}\bar{\Sigma}^{-1}(I-\bar{\gamma}\bar{S}\bar{\Sigma}^{-1})(\tilde{\Gamma}^{(n)})^T\bar{\Sigma}^{-2}\bar{S}^{1/2}
\\
-\bar{\gamma}^3S\bar{S}^{1/2}\bar{\Sigma}^{-2}(\tilde{\Gamma}^{(n)})^T(I-\bar{\gamma}\bar{S}\bar{\Sigma}^{-1})\bar{\Sigma}^{-1}\bar{S}^{1/2}S
\\
+\Xi_{\tilde{\Gamma}}\bar{\Sigma}^{-1/2}
-\bar{\gamma}^2S\bar{S}^{1/2}\bar{\Sigma}^{-3/2}\Xi_{\tilde{X}}\bar{\Sigma}^{-1}\bar{S}^{1/2}
\\
+\bar{\gamma}S(I-\bar{\gamma}\bar{S}\bar{\Sigma}^{-1})\Xi_{\tilde{X}}^T\bar{\Sigma}^{-3/2}
\end{split}
\end{equation}

This dynamics decouples into multiple independent first order and second order systems in which each ${\tilde{\Gamma}}_{ii}$ evolves according to a first order system and each $\tilde{\Gamma}_{ij}$ is a function of past values of $\tilde{\Gamma}_{ij}$ and $\tilde{\Gamma}_{ji}$.

Since $\bar{S}=\max\{S-\Lambda/\bar{\gamma},0\}$, we have that $\bar{\Sigma}=\max\{\Lambda,\bar{\gamma}S\}$ and $\bar{\gamma}S(I-\bar{\gamma}\bar{S}\bar{\Sigma}^{-1})=\min\{\Lambda,\bar{\gamma}S\}$.
Then, in terms of the matrix components, the linearized dynamics may be expressed as
\begin{align}
\Gamma_{ij}(k+1)= l_i X_{ji}(k)r_j - \bar{\gamma} S_i \sqrt{c_ir_i}X_{ij}(k)\sqrt{c_jr_j}+\xi_{ij}(k)\sqrt{r_j}
\\
X_{ij}(k) = r_i \Gamma_{ji}(k) l_j -\bar{\gamma}\sqrt{c_ir_i}\Gamma_{ij}(k)\sqrt{c_jr_j}S_j+\sqrt{r_i}\zeta_{ij}(k)
\label{eq:linearmodel}
\end{align}
around the equilibrium $\bar{\Gamma}_{ij}=\bar{X}_{ij}=\sqrt{S_ic_i}\delta_{ij}$, with $l_i = \min\{\Lambda_i,\bar{\gamma}S_i\}$, $r_i=\frac{1}{\max\{\bar{\gamma} S_i,\Lambda_i\}}$, $c_i = \max\left\{0,1-\frac{\Lambda_i}{\bar{\gamma}S_i}\right\}$ and with $\xi_{ij}(k)$ and $\zeta_{ij}(k)$ being mutually independent with distribution $\mathcal{N}(0,1)$.

This linearized model is valid to the extent that the signal-to-noise ration $1/(\bar{\gamma}S_i)$ is small. Note also that the number of samples is part of the this signal-to-noise ratio through $S_i$ since $S_i\propto \sqrt{N}$ ($Z_pZ_p^T\propto N)$.

\subsection{Dynamics in the diagonal}

The diagonal system goes as follows
\begin{align}
{\Gamma}_{ii}{(k+1)} &= (\bar{\gamma}S_i(1-2\bar{\gamma}\bar{S}_i\bar{\Sigma}_i^{-1})\bar{\Sigma}_i^{-1})^2{\Gamma}_{ii}{(k)}
+(\bar{\gamma}S_i(1-2\bar{\gamma}\bar{S}_i\bar{\Sigma}_i^{-1})\bar{\Sigma}_i^{-1})\bar{\Sigma}_i^{-1/2}\Xi_{X,ii}+\bar{\Sigma}_i^{-1/2}\Xi_{\Gamma,ii}
\\
&=\alpha_i^2\tilde{\Gamma}_{ii}^{(n)}+\alpha_i \sqrt{r_i}\zeta_{ii}+\sqrt{r_i}{{\xi}}_{ii}
\end{align}
where $\alpha_i =\min\left\{\left|\frac{2\Lambda_i}{\bar{\gamma}S_i}-1\right|,\left|\frac{\bar{\gamma}S_i}{\Lambda_i}\right|\right\}$. This is always stable except for $\Lambda_i = \bar{\gamma} S_i$, when it is marginally stable.

We have that the steady-state variance of $\Delta\tilde{\Gamma}_{ii}$ is given by
\begin{equation}
\sigma_{\Gamma,ii}^2 = \frac{r_i}{1-\alpha_i^2}
\enspace.
\end{equation}
Recall that $\tilde{\Gamma}_{ii}$ will have two stable fixed points: $\pm\bar{S}_i^{1/2}$. In order to keep the variance small and to keep a desired confidence interval within the basin of attraction of a single fixed point, we should impose the condition
\begin{equation}
\kappa^2\sigma_{\Gamma,ii}^2\leq \bar{S}_i
\enspace.
\end{equation}
This condition only makes sense when $\Lambda_i<\bar{\gamma}S_i$ so that $\bar{S}_i>0$. In this case, this condition translates to
\begin{equation}
\frac{\kappa^2}{\bar{\gamma}S_i}\frac{1}{1-\left(\frac{2\Lambda_i}{\bar{\gamma}S_i}-1\right)^2}
\leq
S_i \left(1 - \frac{\Lambda_i}{\bar{\gamma}S_i}\right)
\enspace,
\end{equation}
which gives a cubic inequality in $\Lambda_i$. Approximating the cubic by a quadratic lower bound at $\Lambda_i=0$ and another quadratic lower bound at $\Lambda_i=\bar{\gamma}S_i$, we find the sufficient condition
\begin{equation}
\frac{1-\sqrt{1-2\kappa^2/(\bar{\gamma}S_i^2})}{4}
\leq \frac{\Lambda_i}{\bar{\gamma}S_i}
\leq 1 - \frac{\kappa}{2\sqrt{\bar{\gamma}}S_i}
\enspace,
\end{equation}
which requires that $2\kappa^2<\bar{\gamma}S_i^2$. In other words, the signal-to-noise ratio that affects the $i$-th mode limits the length of achievable confidence intervals. Naturally, the above condition only reduces the probability that a change of fixed point would occur. Changes might still happen and contribute negatively to the mean of $\tilde{\Gamma}$. Therefore, if one is to utillize the posterior mean of $\tilde{\Gamma}$ directly in the estimation of the system matrices, it is still necessary to track eventual changes in realization and correct then before averaging.

\subsection{Dynamics of the Off-Diagonal Terms}

Define the variables $\eta=[{r_j}^{-1/2}\Gamma_{ij} ~ ~r_i^{-1/2}\Gamma_{ji}]^T$ and $\rho=[{r_j}^{-1/2}X_{ji} ~ ~r_i^{-1/2}X_{ij}]^T$. Then, the off diagonal dynamics may be written as
\begin{align}
\eta(k+1) &= T \rho(k) + v(k)
\\
\rho(k) &= T \eta(k) + w(k)
\enspace,
\end{align}
where
\begin{equation}
T = \left[\begin{array}{cc}
l_ir_j & -\sqrt{c_ic_j}
\\
-\sqrt{c_ic_j} & l_jr_i
\end{array}
\right]
\end{equation}
and where $v(k)$ and $w(k)$ are independent normally distributed white noite with unit variance.

\begin{theorem}
Suppose the diagonal $\Lambda_{i}$ is strictly increasing for $i=1,\ldots,r$ and that the singular values $S_i$ are strictly decreasing. Suppose further that $\Lambda_i\neq \bar{\gamma}S_i, \forall i$. Then, stable fixed points for the linearized dynamics are characterized by
$\bar{S} = [PSP^T -\Lambda/\bar{\gamma}]_+$ with $P$ being the identity or any other signed permutation that does not permute indices with $\bar{S}_i$ positive.
\end{theorem}

\begin{proof}
Supposed $P=I$. Since $\Lambda_i\neq \bar{\gamma}S_i, \forall i$, $\alpha_i<1, \forall i$ and we only need to check the $2\times 2$ dynamics. 

Let us first consider the case in which $\Lambda_i>\bar{\gamma}S_i, \Lambda_j<\bar{\gamma}S_j$. Then $T$ becomes a diagnoal matrix with elements $\frac{\bar{\gamma}S_i}{\bar{\gamma}S_j}$ and $\frac{\Lambda_j}{\Lambda_i}$. In this case, stability is  possible if only if $S_i<S_j$ and $\Lambda_j<\Lambda_i$, which is in accordance with $\Lambda$ being strictly decreasing. Therefore, the dynamics between $i$ and $j$ is stable and a permutation of these indices would yield an unstable fixed point.

Next consider the case in which $\Lambda_i>\bar{\gamma}S_i, \Lambda_j>\bar{\gamma}S_j$. The matrix $T$ is diagnoal with elements $\frac{\bar{\gamma}S_i}{\Lambda_j}$ and $\frac{\bar{\gamma} S_j}{\Lambda_i}.$ In this case, stability is only possible if $\bar{\gamma}S_i<\Lambda_j$ and $\bar{\gamma}S_j<\Lambda_i$. Suppose $S_i<S_j$, then, from the our initial assumption, $\bar{\gamma}S_i<\bar{\gamma}S_j<\Lambda_j$. If $\Lambda_j<\Lambda_i$, then $\Lambda_i>\bar{\gamma}S_j$. Therefore, the dynamics between $i$ and $j$ is stable and a permutation may or may not result in an unstable fixed point.

At last, consider the case in which$\Lambda_i<\bar{\gamma}S_i$ and $\Lambda_j<\bar{\gamma}S_j$. By Jury's criterion,  $T$ is Schur stable if and only if
$|T|<1$, $1+\tr T+|T|>0$ and $1-\tr T+|T|>0$.

Developing the expressions, we have that
\begin{align}
|T| &= \frac{\Lambda_i\Lambda_j}{\bar{\gamma}^2S_iS_j}
-\left(1-\frac{\Lambda_i}{\bar{\gamma}S_i}\right)\left(1-\frac{\Lambda_j}{\bar{\gamma}S_j}\right)
=\frac{\Lambda_i}{\bar{\gamma}S_i}+\frac{\Lambda_j}{\bar{\gamma}S_j}-1
\end{align}
and
\begin{align}
\tr T 
&=
\frac{\Lambda_i}{\bar{\gamma}S_j}+
\frac{\Lambda_j}{\bar{\gamma}S_i}
\end{align}

We see from the above expressions that the conditions $|T|<1$ and $1+\tr T+|T|>0$ are always true. It remains to test $1-\tr T+|T|>0$, which is equivalent to
\begin{equation}
\frac{\Lambda_i}{\bar{\gamma}S_i}+\frac{\Lambda_j}{\bar{\gamma}S_j}
-\frac{\Lambda_i}{\bar{\gamma}S_j}-\frac{\Lambda_j}{\bar{\gamma}S_i}
>0
\end{equation}
Reorganizing the terms, this condition is equivalent to
\begin{equation}
(\Lambda_j-\Lambda_i)(S_i-S_j)>0
\end{equation}
Given $S_i>S_j$, this is equivalent to $\Lambda_i<\Lambda_j$, which concludes the proof.

\end{proof}


\begin{remark}
As it can be seen in the proof above, we loose stability of the linearized model for $\Lambda_i=\Lambda_j$ or $S_i=S_j$. Similarly, as shown below, the steady-state variance goes to infinity as $\Lambda_i$ approaches $\Lambda_j$ or $S_i$ approaches $S_j$. This reflects an inherient difficulty of the estimator in distinguishing data in the two subspaces. 
\end{remark}

The steady-state covariance $\Sigma_{\rho}$ must satisfy the Lyapunov equation
$
T\Sigma_{\rho}T^T-\Sigma_{\rho} = -I
$
.
Because $T$ is symmetric, we find the explicit solution \begin{equation}
\Sigma_{\rho} = \sum_{n=0}^{\infty} {T}^n(T^T)^{n}
= \sum_{n=0}^{\infty} T^{2n}
=(I-T^2)^{-1}
\enspace.
\label{eq:sigij}
\end{equation}
Computing the explicit inverse, we obtain the closed-form steady-state covariance between $\Delta\tilde{\Gamma}_{ij}$ and $\Delta\tilde{\Gamma}_{ji}$ (here shown for the case $\Lambda_i<\bar{\gamma}S_i,\Lambda_j<\bar{\gamma}S_j$):
\begin{equation}
\footnotesize
\Sigma_{\Gamma} = \frac{\bar{\gamma}S_i^2S_j^2}{(\Lambda_i^2-\Lambda_j^2)(S_j^2-S_i^2)}
\left[\begin{array}{cc}
\frac{1}{S_j}-\frac{1}{S_j}\left(\frac{\Lambda_j}{\bar{\gamma}S_i}\right)^2-\frac{1}{S_j}
\left(1-\frac{\Lambda_i}{\bar{\gamma} S_i}\right)\left(1-\frac{\Lambda_j}{\bar{\gamma} S_j}\right)
& 
-\frac{1}{\sqrt{S_iS_j}}
\left(\frac{\Lambda_i}{\bar{\gamma}S_j}+
\frac{\Lambda_j}{\bar{\gamma}S_i}
\right)
\sqrt{1-\frac{\Lambda_i}{\bar{\gamma} S_i}}\sqrt{1-\frac{\Lambda_j}{\bar{\gamma} S_j}}
\\
-\frac{1}{\sqrt{S_iS_j}}
\left(\frac{\Lambda_i}{\bar{\gamma}S_j}+
\frac{\Lambda_j}{\bar{\gamma}S_i}
\right)
\sqrt{1-\frac{\Lambda_i}{\bar{\gamma} S_i}}\sqrt{1-\frac{\Lambda_j}{\bar{\gamma} S_j}}
&
\frac{1}{S_i}-\frac{1}{S_i}\left(\frac{\Lambda_i}{\bar{\gamma}S_j}\right)^2-\frac{1}{S_i}
\left(1-\frac{\Lambda_i}{\bar{\gamma} S_i}\right)\left(1-\frac{\Lambda_j}{\bar{\gamma} S_j}\right)
\end{array}
\right]
\end{equation}

Recall that this $2\times2$ dynamic is associated to the stable fixed point $\tilde{\Gamma}_{ii}=\bar{S}_i^{1/2}$, $\tilde{\Gamma}_{jj}=\bar{S}_j^{1/2}$, $\tilde{\Gamma}_{ij}=\tilde{\Gamma}_{ji}=0$. However, four unstable fixed points exist at $\tilde{\Gamma}_{ii}=0$, $\tilde{\Gamma}_{jj}=0$, $\tilde{\Gamma}_{ij}=\pm\bar{S}_i^{1/2}$ and $\tilde{\Gamma}_{ji}=\pm\bar{S}_j^{1/2}$.
In order to keep the state far enough from such fixed points, one could impose the condition $v\Sigma_{\Gamma}^{-1}v^T\geq\bar{\kappa}^2$ for $v^T=[-\bar{S}_i^{1/2} ~\bar{S}_j^{1/2}]$, which is the unstable fixed point closest to the stable one. Appling (\ref{eq:sigij}), this condition leads to 
\begin{equation}
\begin{split}
\bar{\kappa}^2\leq \bar{\gamma}S_iS_j\left[
\left(1-\left(\frac{\Lambda_i}{\bar{\gamma}S_j}\right)^2\right)
\left(1-\frac{\Lambda_i}{\bar{\gamma}S_i}\right)
+
\left(1-\left(\frac{\Lambda_j}{\bar{\gamma}S_i}\right)^2\right)
\left(1-\frac{\Lambda_j}{\bar{\gamma}S_j}\right)
\right.
\\
\left.
-2\left(
\frac{\Lambda_i}{\bar{\gamma}S_j}+\frac{\Lambda_j}{\bar{\gamma}S_i}\right)\left(1-\frac{\Lambda_i}{\bar{\gamma}S_i}\right)\left(1-\frac{\Lambda_j}{\bar{\gamma}S_j}
\right)
-\left(2-
\frac{\Lambda_i}{\bar{\gamma}S_i}-\frac{\Lambda_j}{\bar{\gamma}S_j}\right)\left(1-\frac{\Lambda_i}{\bar{\gamma}S_i}\right)\left(1-\frac{\Lambda_j}{\bar{\gamma}S_j}
\right)
\right]
\end{split}
\end{equation}
Observing that the right-hand side is zero when $i=j$, we may add and subtract to it terms such as $\left(\Lambda_i/\bar{\gamma}S_i\right)^2$ in order to obtain the equivalent condition 
\begin{equation}
\begin{split}
\bar{\kappa}^2\leq \bar{\gamma}S_iS_j\left[
\left(\left(\frac{\Lambda_j}{\bar{\gamma}S_j}\right)^2-\left(\frac{\Lambda_i}{\bar{\gamma}S_j}\right)^2\right)
\left(1-\frac{\Lambda_i}{\bar{\gamma}S_i}\right)
+
\left(\left(\frac{\Lambda_i}{\bar{\gamma}S_i}\right)^2-\left(\frac{\Lambda_j}{\bar{\gamma}S_i}\right)^2\right)
\left(1-\frac{\Lambda_j}{\bar{\gamma}S_j}\right)
\right.
\\
\left.
-2\left(
\frac{\Lambda_i}{\bar{\gamma}S_j}+\frac{\Lambda_j}{\bar{\gamma}S_i}-\frac{\Lambda_i}{\bar{\gamma}S_i}-\frac{\Lambda_j}{\bar{\gamma}S_j}\right)\left(1-\frac{\Lambda_i}{\bar{\gamma}S_i}\right)\left(1-\frac{\Lambda_j}{\bar{\gamma}S_j}
\right)
\right]
\end{split}
\end{equation}
Our conditions on $i$ and $j$ ensure that the last term on the right-hand side is non-negative. Using the bound $\Lambda_i>\Lambda_j$, this results into the sufficient condition
\begin{equation}
\bar{\kappa}^2\leq \bar{\gamma}S_iS_j(\Lambda_i^2-\Lambda_j^2)\left[
\frac{1-\frac{\Lambda_j}{\bar{\gamma}S_j}}{\bar{\gamma}^2S_i^2}
-
\frac{1-\frac{\Lambda_j}{\bar{\gamma}S_i}}{\bar{\gamma}^2S_j^2}
\right]
=\frac{\Lambda_i^2-\Lambda_j^2}{\bar{\gamma}S_iS_j}(S_j-S_i)(S_j+S_i-\Lambda_j/\bar{\gamma})
\enspace.
\end{equation}
Solving for $\Lambda_i$, we arrive at the design condition
\begin{equation}
\Lambda_i^2 \geq \Lambda_j^2 + \frac{\bar{\gamma}S_iS_j\bar{\kappa}^2}{(S_j-S_i)(S_j+S_i-\Lambda_j/\bar{\gamma})}
\enspace.
\end{equation}
This condition also ensures boundedness of the covariance $\Sigma_{\Gamma,ij}$ as the same bound would also suffice to achieve $\tr \text{diag}(S_i^{-1},S_j^{-1})\Sigma_{\Gamma}\leq 2\bar{\kappa}^{-2}$.

\section{Covariance in $\tilde{\Gamma}\tilde{X}$ and Mean Squared Error}

Here we consider the error $\epsilon = \Delta\tilde{\Gamma}\bar{X}+\bar{\Gamma}\Delta\tilde{X}$. The contribution from the diagonal terms may be obtained from the variance derived above and from (\ref{eq:linearmodel}): 
\begin{equation}
\begin{split}
\text{E}[\epsilon_{ii}^2] = 2\sigma_{\Gamma,ii}^2\bar{S}_i(1+r_il_i-\bar{\gamma}c_ir_iS_i) = 4 \sigma_{\Gamma,ii} \bar{S}_i\Lambda_i/(\bar{\gamma}S_i) = \bar{\gamma}^{-1}
\enspace.
\end{split}
\end{equation}
Remarkably, the variance contribution from the diagonal terms does not depend on $\Lambda$. 
To computed the contribution from the off-diagonal terms, we employ the covariance derived above and (\ref{eq:linearmodel}) to obtain, for $i>j$:

\begin{equation}
\begin{split}
\text{E}[\epsilon_{ij}^2+\epsilon_{ji}^2]
= 
2\Sigma_{\Gamma,11}\bar{S}_j + 2\Sigma_{\Gamma,22}\bar{S}_i-2(\Sigma_{\Gamma,11}\bar{S}_j+\Sigma_{\Gamma,22}\bar{S}_i)\sqrt{c_ic_j}-2\Sigma_{\Gamma,12}(l_ir_j+l_jr_i)\sqrt{\bar{S}_i\bar{S}_j}
\\
=
\frac{2 \bar{\gamma}S_i^2S_j^2}{(\Lambda_i^2-\Lambda_j^2)(S_j^2-S_i^2)}\left[\frac{\Lambda_i}{\bar{\gamma}S_i}
\left(1-\frac{\Lambda_j^2}{\bar{\gamma}^2S_i^2}-
\left(1-\frac{\Lambda_i}{\bar{\gamma}S_i}\right)\left(1-\frac{\Lambda_j}{\bar{\gamma}S_j}\right)
\right)
\left(1-\frac{\Lambda_j}{\bar{\gamma}S_j}\right)
\right.
\\
+
\left.
\frac{\Lambda_j}{\bar{\gamma}S_j}\left(1-\frac{\Lambda_i^2}{\bar{\gamma}^2S_j^2}-
\left(1-\frac{\Lambda_i}{\bar{\gamma}S_i}\right)\left(1-\frac{\Lambda_j}{\bar{\gamma}S_j}\right)
\right)
\left(1-\frac{\Lambda_i}{\bar{\gamma}S_i}\right)
-\left(\frac{\Lambda_i}{\bar{\gamma}S_j}+\frac{\Lambda_j}{\bar{\gamma}S_i}\right)^2\left(1-\frac{\Lambda_i}{\bar{\gamma}S_i}\right)\left(1-\frac{\Lambda_j}{\bar{\gamma}S_j}\right)
\right]
\end{split}
\end{equation}
As in the previous section, observing that the right-hand side is zero when $i=j$, we may add and subtract to it terms such as $\left(\Lambda_i/\bar{\gamma}S_i\right)^2$ in order to obtain the simplified expression
\begin{align}
\text{E}[\epsilon_{ij}^2+\epsilon_{ji}^2]
&=
\frac{2 \bar{\gamma}S_i^2S_j^2}{(\Lambda_i^2-\Lambda_j^2)(S_j^2-S_i^2)}\left[\left(\frac{\Lambda_i^2}{\bar{\gamma}^2S_i^2}-\frac{\Lambda_j^2}{\bar{\gamma}^2S_i^2}\right)\left(1-\frac{\Lambda_j}{\bar{\gamma}S_j}\right)
+
\left(\frac{\Lambda_j^2}{\bar{\gamma}^2S_j^2}-\frac{\Lambda_i^2}{\bar{\gamma}^2S_j^2}\right)\left(1-\frac{\Lambda_j}{\bar{\gamma}S_j}\right)
\right]
\\
&=
\frac{2 \bar{\gamma}S_i^2S_j^2}{(S_j^2-S_i^2)}\left(
\frac{1-\frac{\Lambda_j}{\bar{\gamma}S_j}}{\bar{\gamma}^2S_i^2}-
\frac{1-\frac{\Lambda_i}{\bar{\gamma}S_i}}{\bar{\gamma}^2S_j^2}
\right)
\\
&=\frac{2}{\bar{\gamma}}\left(
1 - \frac{\Lambda_jS_j/\bar{\gamma}-\Lambda_iS_i/\bar{\gamma}}{S_j^2-S_i^2}
\right)
\label{eq:mseij}
\end{align}

Including the bias term $-\Lambda_i/\bar{\gamma}$, we can now derive the mean squared error as

\begin{equation}
\text{MSE} \approx \frac{r}{\bar{\gamma}}+ \sum_{i=1}^r\frac{\Lambda_i^2}{\bar{\gamma}^2}
+\sum_{i>j}^r 
\frac{2}{\bar{\gamma}}\left(
1 - \frac{\Lambda_jS_j/\bar{\gamma}-\Lambda_iS_i/\bar{\gamma}}{S_j^2-S_i^2}\right)
\enspace,
\end{equation}
where the approximation is valid to the extent the linear model is valid, which depends on the signal-to-noise ratio $1/(\bar{\gamma}S_i)$. 
Disregarding the stability condition, this MSE is minimized by
\begin{equation}
\Lambda_i^* = \sum_{j\neq i}\frac{S_i}{S_i^2-S_j^2}
\enspace.
\end{equation}
If we impose the stability condition, then the MSE is minimized by the isotonic projection of $\Lambda^*$ on the cone $0<\Lambda_1<\Lambda_2<\cdots<\Lambda_r$. Notice also from (\ref{eq:mseij}) that the choice $\Lambda_iS_i=\text{const}$ is also interesting as it is the only choice that cancels the effects of narrow spectral gaps.

\section{Invariant Loss Function and Equivariant Estimator}

In previous works, we provided an equivariant prior distribution for the noise term $G_f$ with respect to group operation of multiplication by lower triangular Toeplitz matrices. Equivariance with respect to this operation would grant estimators that are consistent even when the data is cascaded with a linear filter. However, at the time we have not provided an associated invariant loss function, which would be a necessary ingredient to obtain an equivariant estimator. In this section we give an invariant loss function and derive such equivariant estimator.

Consider the function
\begin{equation}
\ell(\hat{H}_{fp},\hat{G}_f^{-1}) = \text{E}\left[
\|\hat{G}_f^{-1}\hat{H}_{fp}Z_p-G_f^{-1}H_{fp}Z_p\|^2+\tr (G_f\hat{G}_f^{-1}-I)-\ln|\hat{G}_f^{-1}G_f|
\right]
\enspace,
\end{equation}
where the expectations are taken with respect to the posterior on $G_f$ and $H_{fp}$. From (\ref{eq:main}), we have that this function is invariant with respect to left multiplication of $H_{fp}$ and $G_f$ by a non-singular matrix. In addition, this function is strictly convex and  non-negative, reaching zero if and only if $\hat{G}_f=G_f$ and $\hat{H}_{fp}=H_{fp}$ with probability one. Setting the derivative equal to zero and using the fact that $Z_p$ is full row rank, we find the equivariant estimator
\begin{align}
\hat{G}_f &= \text{E}[G_f]
\\
\hat{H}_{fp} &= \hat{G}_f\text{E}[G_f^{-1}H_{fp}]
\end{align}
An alternative loss function that is also invariant with respect to translations in $H_{fp}$ is given by 
\begin{equation}
\ell(\hat{H}_{fp},\hat{G}_f^{-1}) = \text{E}\left[
\|{G}_f^{-1}\hat{H}_{fp}Z_p-G_f^{-1}H_{fp}Z_p\|^2+\tr (G_f^{-1}\hat{G}_f-I)-\ln|\hat{G}G_f^{-1}|
\right]
\enspace.
\end{equation}
In this case the equivariant estimator would become
\begin{align}
\hat{G}_f &= \text{E}[G_f^{-1}]^{-1}
\\
\hat{H}_{fp} &= E[(G_fG_f^T)^{-1}]^{-1}\text{E}[(G_fG_f^T)^{-1}H_{fp}]
\end{align}

\section{Conclusion}

In this report we presented a series of accessory results that may prove helpful in advancing Bayesian subspace identification. Fixing the realization is necessary when estimating the system matrices from the state $X_p$. Characterizing the variance is helpful in choosing the hyperparameters optimally. A similar approach to the one in this report may be applied to obtain closed-form expressions for the variance of the long-run average of $H_{fp}$ and help in choosing the simulation horizon of the Gibbs sampler.

\bibliographystyle{plain}
\bibliography{RobustBayes}

\end{document}